\documentclass[11pt]{article}
\usepackage[final]{acl}

\usepackage{times}
\usepackage{latexsym}
\usepackage[T1]{fontenc}
\usepackage[utf8]{inputenc}
\usepackage{microtype}
\usepackage{inconsolata}
\usepackage{graphicx}
\usepackage{amsmath}
\usepackage{amssymb}
\usepackage{booktabs}
\usepackage{multirow}
\usepackage{xspace}
\usepackage{tikz}
\usetikzlibrary{arrows.meta,positioning,fit,backgrounds,calc}
\definecolor{sredblue}{HTML}{0F6E8C}
\definecolor{judgered}{HTML}{D1495B}
\definecolor{reasonorange}{HTML}{E07A1F}

\newcommand{\ours}{Reason2Vec\xspace}
\newcommand{\oursm}{\mbox{Reason2Vec-4B}\xspace}
\newcommand{\oursdr}{\mbox{Reason2Vec-DR}\xspace}
\newcommand{\oursag}{\mbox{Reason2Vec-Agent}\xspace}
\newcommand{\ndcg}{nDCG@10\xspace}
\newcommand{\sg}{\mathrm{sg}}
\newcommand{\best}[1]{\textbf{#1}}
\title{Reason2Vec: Dense Retrievers Can Teach Themselves with LLM Reasoning}
\author{
  \textbf{Abdelrahman Abdallah\textsuperscript{1}, Mohammed Ali\textsuperscript{1}, Amit Agarwal
\textsuperscript{2}, } \\ \textbf{Hitesh Laxmichand Patel\textsuperscript{2},  Muhammad Abdul-Mageed $^{\textsuperscript{3},\lambda}$, Adam Jatowt\textsuperscript{1} } \\
  \textsuperscript{1}University of Innsbruck \quad   \textsuperscript{2}Oracle AI  \quad\textsuperscript{3}University of British Columbia \\
  $^{\lambda}$Canada Research Chair in NLP and ML \\
  \texttt{\{abdelrahman.abdallah,adam.jatowt\}@uibk.ac.at} \\
  \texttt{muhammad.mageed@ubc.ca}
}

\begin{document}
\maketitle
\begin{abstract}
Retrievers for reasoning-intensive search get their strongest results by calling a large language model (LLM) for every query, either to write out the reasoning behind the query or to search as an agent. We study whether a dense retriever can instead learn this reasoning during training, so that the original query suffices at test time. We propose \ours, which treats the LLM-written reasoning texts that already accompany training queries as privileged information: the retriever reads a query's reasoning text token by token to rank candidate documents, and its own single vector of the original query is trained to reproduce that ranking. With the original queries, \oursm reaches 44.5 \ndcg on BRIGHT, 6.2 points above the best published retriever that uses no LLM at test time, and it also leads on TEMPO and BRIGHT-Pro. It matches the same recipe trained without privileged reasoning even when that recipe reads GPT-4's reasoning at test time. Used as the search tool of an open-weight agent, \oursm scores 5.0 points above NVIDIA's agentic retrieval pipeline with the same LLM. Our code, data, and models are publicly available.\footnote{\url{https://github.com/DataScienceUIBK/Reason2Vec}}
\end{abstract}

\begin{figure*}[!t]
\centering
\includegraphics[width=\textwidth]{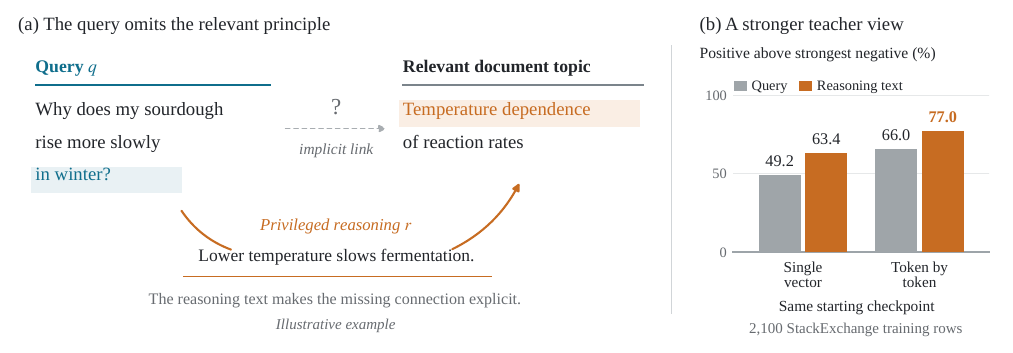}
\caption{\textbf{Reasoning makes implicit relevance easier to recognize.}
(a) An illustrative query requires a link from winter temperatures to reaction rates.
(b) At the starting checkpoint, how often each reading ranks the positive document above the negative one that the query vector scores highest, on 2,100 StackExchange training rows. Reading the reasoning text token by token is best.}
\label{fig:motivation}
\end{figure*}
\section{Introduction}
\label{sec:intro}

In reasoning-intensive retrieval, a document is relevant because of the reasoning that connects it to the query, and the two often share few words. In the example of Figure~\ref{fig:motivation}a, a question about bread rising slowly in winter is answered by a page on how temperature controls reaction rates, which however does not mention bread. BRIGHT benchmark \citep{su2024bright} collects queries of this kind in twelve domains. Dense retrievers trained on synthetic reasoning-intensive data have recently showed improved performance on BRIGHT \citep{shao2025reasonir,das2025rader,chen2025reasonembed,long2025diver,nvidia2026llamanvembed,abdallah2026llm}.

The most effective methods on this benchmark call a large language model (LLM) for every query. Some require the LLM generate the reasoning behind the query and then retrieve using that text, which increases performance on BRIGHT by up to 12.2 points \citep{su2024bright}. Others let an LLM agent search the corpus and judge the documents, with a gain that depends heavily on the LLM: NVIDIA's agentic pipeline gains 12.5 points with Claude Opus 4.5 and 3.0 with an open-weight model \citep{esfandiarpoor2026agentic}. In both cases every query carries the cost of an LLM call. We are interested in \emph{whether a retriever can learn this reasoning during training, so that it needs only the original query at test time}.

We study this question through the lens of learning using privileged information \citep{vapnik2009lupi}, in which a teacher sees, during training, inputs that the student never sees at test time. Reasoning-intensive training data, such as ReasonEmbed \citep{chen2025reasonembed}, already contains such data. Its training set \citep{chen2025reasonembed} pairs every query with a reasoning text that an LLM wrote from the query alone. ReasonEmbed uses these texts only to weight its training loss. The texts carry information that the query lacks. Before training, the query vector ranks the positive document above its hardest negative for only 49.2\% of 2,100 StackExchange training rows. Against the same negatives, a single vector of the reasoning text reaches 63.4\%, and reading the text token by token reaches 77.0\% (Figure~\ref{fig:motivation}b). 

\begin{figure*}[t]
\centering
\includegraphics[width=\textwidth]{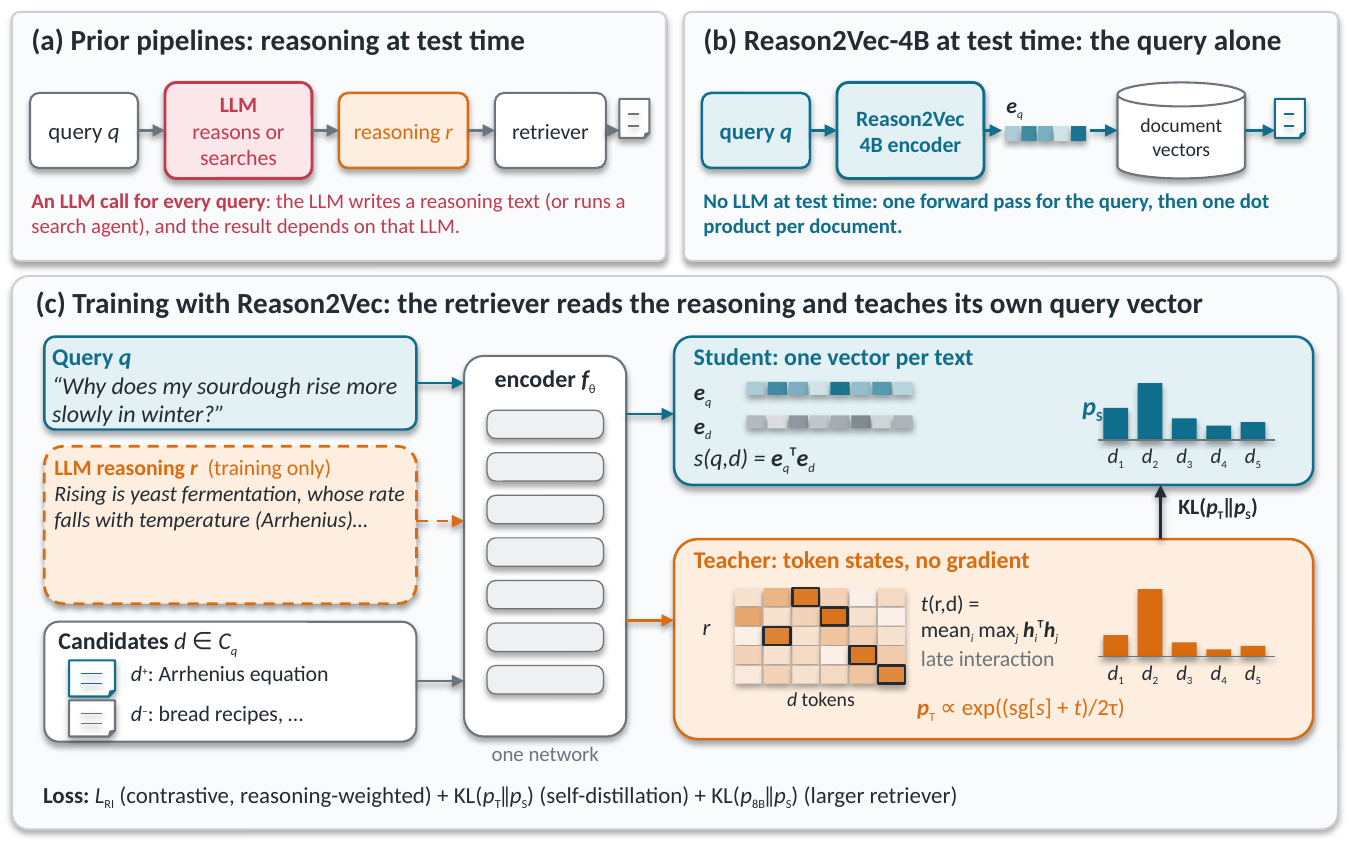}
\caption{\textbf{Reasoning in training (not at test time).} (a) Prior pipelines call an LLM for every query to write a reasoning text or to search, and the retriever reads its output. (b) A retriever trained with \ours encodes the original query into a single vector and needs no LLM at test time. (c) During training, the same encoder reads the LLM's reasoning token by token (orange, the teacher) and ranks the candidate documents; its single vector of the original query (blue, the student) learns the teacher's ranking through a KL loss. The example query and reasoning are illustrative.}
\label{fig:overview}
\end{figure*}

We introduce \textbf{\ours}, a training method in which the retriever is its own privileged teacher (Figure~\ref{fig:overview}). During training, the network reads a query's reasoning text token by token and ranks the candidate documents by late interaction \citep{khattab2020colbert}. Its single vector of the original query is then trained to reproduce that ranking. Because the teacher is the student network itself, it needs no separate model and improves as the encoder improves. 
At test time there is no reasoning text, and the trained model, \oursm, is an ordinary dense retriever that encodes the query once.
Latent-reasoning retrievers such as LaSER \citep{laser2026} also distill a view that reads the reasoning text into a view of the query, but their teacher view compresses the text into a single vector, its target comes from that view alone, and the student runs latent reasoning steps at test time. In \ours, the teacher reads the reasoning text token by token, its target adds the student's own score, and the student adds no token and no latency at test time (Section~\ref{sec:related}).

Two choices distinguish this teacher from simpler alternatives, and we test both (Figure~\ref{fig:motivation}b and Section~\ref{sec:res-ablation}). First, the teacher reads the text token by token, because a reasoning text is long and names several concepts that a single vector would blur. Second, its input is the reasoning text. A \emph{query teacher}, which reads the query token by token, helps mainly on the coding domains. Giving it the reasoning text instead, which makes it a \emph{reasoning teacher}, adds 1.63 points and raises all seven StackExchange domains. We combine the self-distillation with two simpler training signals, graded positives and distillation from a larger retriever, and with new training data built from real questions.

We evaluate \oursm on BRIGHT and on three benchmarks that played no role in its design. TEMPO \citep{tempo2026} contains questions that require temporal reasoning, R2MED \citep{li2025r2med} provides medical questions, and BRIGHT-Pro \citep{zhao2026brightpro} requires evidence that experts collected for BRIGHT's StackExchange questions. We compare with published retrievers, including models that reason at test time, and we also use \oursm as the search tool of an LLM agent.

Our contributions are as follows:
\textbf{(1) } We propose \ours, a training method in which a dense retriever is its own privileged teacher. During training, the retriever reads the reasoning text of each query token by token and teaches its single vector of the original query to rank documents as this reading does (Section~\ref{sec:teacher}). At test time it then needs no LLM call.
\textbf{(2)} We show that both parts of the teacher matter: its token-by-token reading and the reasoning text it reads. Before training, reading the reasoning text token by token separates the positive from the query vector's hardest negative far better than a single vector of the same text (Figure~\ref{fig:motivation}b). After training, the model taught with the reasoning text scores higher than the model taught with the query on all seven StackExchange domains (Section~\ref{sec:res-ablation}).
\textbf{(3) } \oursm reaches 44.5 \ndcg on BRIGHT and leads the published retrievers on BRIGHT, TEMPO and BRIGHT-Pro. It matches the same recipe with a query teacher even when that recipe reads GPT-4's reasoning at test time, and as an agent's search tool it outperforms NVIDIA's agentic pipeline using the same LLM.

\section{Related Work}
\label{sec:related}

\paragraph{Reasoning-intensive retrieval.} Retrievers for this task \citep{wei2026survey} either learn from synthetic reasoning-intensive data and encode the query once \citep{shao2025reasonir,das2025rader,chen2025reasonembed,long2025diver,nvidia2026llamanvembed,abdallah2026bracketrank}, or add reasoning at test time, as generated text \citep{liu2025rite,wang2026cret1,holdcroft2026magnitude,luo2026aura} or latent reasoning steps \citep{laser2026,tsai2025gircse,luo2026shift,zhou2026rglt}. \ours uses reasoning text only during training, and the trained retriever encodes the query once.

\paragraph{Distillation and privileged information.} Dense retrievers often distill a stronger ranker that reads the same query, such as a cross-encoder \citep{hofstatter2020margin,ren2021rocketqav2} or a late-interaction model \citep{lin2020distilling}. Learning using privileged information \citep{vapnik2009lupi,lopezpaz2016unifying} instead gives the teacher inputs that exist only in training, and when teacher and student share a model it becomes self-distillation, as in context distillation \citep{askell2021general,snell2022context} and on-policy self-distillation \citep{zhao2026selfdistilled}. In retrieval, Hindsight \citep{paranjape2022hindsight} uses a teacher that sees the target output, BGE-M3 \citep{chen2024bgem3} and DEBATER \citep{ji2025debater} distill within one model. Our teacher is the retriever reading the reasoning text token by token, and our student is the query vector.

\paragraph{Reasoning text as a training signal.} Three recent retrievers also learn from an LLM-written reasoning text during training, and all three turn it into latent reasoning that runs at test time. LaSER \citep{laser2026}, the closest work, encodes the query together with its reasoning text into a single vector of the same model, and a KL term over the batch's documents distills this view's ranking into a view that sees the query and three latent thinking steps. RGLT \citep{zhou2026rglt} appends 17 tokens to the query and trains them to reconstruct the reasoning text and to change the ranking from stage to stage as growing prefixes of the reasoning text do, and SHIFT \citep{luo2026shift} trains three latent steps to predict the reasoning text. \ours differs from all three in three ways. (i) Its teacher scores each candidate by late interaction over the tokens of the reasoning text (Figure~\ref{fig:motivation}b), instead of encoding the text into a single vector or predicting it. (ii) Its target adds the student's own current score to the teacher's, whereas the targets of LaSER and RGLT come from the reasoning view alone and SHIFT has no ranking target. (iii) At test time the model encodes the query alone, with no extra tokens and no added latency.

\paragraph{LLMs in the retrieval loop.} LLMs also help at test time by expanding queries \citep{gao2023hyde,wang2023query2doc,jiang2025deepretrieval}, reranking \citep{sun2023rankgpt,liu2025reasonrank,weller2025rank1} or searching as agents \citep{yao2023react,jin2025searchr1,esfandiarpoor2026agentic,agentir2026}, at the cost of an LLM call per query. \oursm needs no such call and can serve as an agent's search tool (Section~\ref{sec:res-agent}).

\section{\ours: Self-Distillation with Privileged Reasoning}
\label{sec:method}

\ours keeps ReasonEmbed's objective (Section~\ref{sec:setting}) and adds a privileged reasoning teacher (Section~\ref{sec:teacher}) that passes what each query's reasoning text adds to the query vector. Graded positives (Section~\ref{sec:graded}) and distillation from a larger retriever (Section~\ref{sec:kd8}) support it.

\subsection{Setting}
\label{sec:setting}
A dense retriever $f_\theta$ maps a text $x$ to a unit vector $\mathbf{e}_x$, the normalized final hidden state at the end-of-sequence token of a decoder-only language model. Queries start with a short task instruction. The score of a document $d$ for a query $q$ is $s(q,d)=\mathbf{e}_q^{\top}\mathbf{e}_d$. Each training row pairs $q$ with positive documents, hard negatives and a reasoning text $r$. An LLM writes $r$ from the query alone, with BRIGHT's reasoning prompt \citep{su2024bright} asking it to identify the essential problem, reason step by step about what information would help, and draft an answer. Such a text tends to name the principles, theorems or techniques that the query leaves implicit.

\paragraph{Base objective.} For each query in a batch $\mathcal{B}$, the candidate set $\mathcal{C}_q$ contains one sampled positive $d^{+}$, the query's hard negatives, and every other document in the batch. The student distribution over the candidates is
\begin{equation}
p_S(d\mid q)=\frac{\exp\big(s(q,d)/\tau\big)}{\sum_{d'\in\mathcal{C}_q}\exp\big(s(q,d')/\tau\big)},
\label{eq:ps}
\end{equation}
and the contrastive loss of a query is $\ell(q)=-\log p_S(d^{+}\mid q)$ \citep{oord2018cpc,karpukhin2020dpr}. We follow ReasonEmbed's recipe \citep{chen2025reasonembed}, which weights each query by how much its reasoning text helps. With $\ell(r)$ the loss of the same row when the query is replaced by its reasoning text, computed without gradient, the weight is $w_q\propto\min\big(\ell(q)/\ell(r),\kappa\big)$ with $\kappa=5$, normalized over the batch, and $\mathcal{L}_{\mathrm{RI}}=\sum_{q\in\mathcal{B}}w_q\,\ell(q)$.

\subsection{The Privileged Reasoning Teacher}
\label{sec:teacher}
The teacher is the retriever itself, reading the reasoning text instead of the query. Reasoning texts are long (in the StackExchange domains most exceed 1,000 tokens), so the teacher reads them token by token. Let $\mathbf{h}_1,\dots,\mathbf{h}_{|x|}$ be the normalized final-layer token states of $f_\theta$ for a text $x$, computed without gradient. The teacher scores a candidate by late interaction \citep{khattab2020colbert}, which matches each token of the reasoning text with its most similar token in the document:
\begin{equation}
t(r,d)=\frac{1}{|r|}\sum_{i=1}^{|r|}\max_{1\le j\le |d|}\mathbf{h}_i(r)^{\top}\mathbf{h}_j(d).
\label{eq:maxsim}
\end{equation}
It combines this score with the student's current score, $z(d)=\sg[s(q,d)]+t(r,d)$, into the distribution
\begin{equation}
p_T(d\mid q,r)=\frac{\exp\big(z(d)/2\tau\big)}{\sum_{d'\in\mathcal{C}_q}\exp\big(z(d')/2\tau\big)},
\label{eq:pt}
\end{equation}
where $\sg[\cdot]$ stops the gradient, and the student is trained toward it:
\begin{equation}
\mathcal{L}_{\mathrm{SD}}=\frac{1}{|\mathcal{B}|}\sum_{q\in\mathcal{B}}\mathrm{KL}\big(p_T(\cdot\mid q,r)\,\Vert\,p_S(\cdot\mid q)\big).
\label{eq:lsd}
\end{equation}

\ours thus keeps ReasonEmbed's weight and adds the teacher's ranking as a target for the query vector. The loss is zero exactly when $s(q,d)=t(r,d)+c_q$ for every candidate, with $c_q$ a constant per query, that is, when the query vector ranks the candidates as the token-by-token reading does. Mixing in the student's own score places each target halfway between the student and the teacher, so the student moves gradually.

Replacing $r$ by $q$ in Equations~\eqref{eq:maxsim} and~\eqref{eq:pt} gives the query teacher, a token-by-token self-distillation without privileged information, which separates the teacher's \emph{input} from its token-by-token \emph{view} (Section~\ref{sec:res-ablation}).

\subsection{Graded Positives}
\label{sec:graded}
ReasonEmbed's rows list several positives per query, each labelled relevant by an LLM annotator, and some are much more relevant than others. We regrade the positives (up to 32 per row) of the seven StackExchange-domain files with Qwen3.8-27B \citep{qwen2026qwen38}, using ReasonEmbed's 1--5 annotation prompt, and we read the expected grade $\mathbb{E}[g]=\sum_{k=1}^{5}k\,p(k)$ from the model's probabilities over the five grade tokens. When a row is sampled, its positive document is drawn with probability proportional to $\max(\mathbb{E}[g]-2,\,0.1)$, which lowers the share of draws that go to weak positives ($\mathbb{E}[g]<2.3$) from 55.0\% to 26.8\%. The other files keep uniform sampling.

\subsection{Distillation from a Larger Retriever}
\label{sec:kd8}
We also train an 8B retriever with $\mathcal{L}_{\mathrm{RI}}+\mathcal{L}_{\mathrm{SD}}$ and graded positives on part of the training data (Section~\ref{sec:setup}) and distill its single-vector scores into the 4B student. With $p_{8\mathrm{B}}$ the distribution of Equation~\eqref{eq:ps} computed by the frozen 8B model for the same query and candidates, the term is $\mathcal{L}_{8\mathrm{B}}=\frac{1}{|\mathcal{B}|}\sum_{q}\mathrm{KL}(p_{8\mathrm{B}}\Vert p_S)$. The final objective is
\begin{equation}
\mathcal{L}=\mathcal{L}_{\mathrm{RI}}+\mathcal{L}_{\mathrm{SD}}+\mathcal{L}_{8\mathrm{B}}.
\label{eq:total}
\end{equation}

\section{Experimental Setup}
\label{sec:exp}

\subsection{Training Data}
\label{sec:data}

\begin{table*}[!t]
\centering
\small
\setlength{\tabcolsep}{4.2pt}
\resizebox{\textwidth}{!}{%
\begin{tabular}{@{}l|ccccccc|cc|ccc|c@{}}
\toprule
& \multicolumn{7}{c|}{StackExchange} & \multicolumn{2}{c|}{Coding} & \multicolumn{3}{c|}{Mathematics} & \\
Model & Bio. & Earth. & Econ. & Psy. & Rob. & Stack. & Sus. & Leet. & Pony & AoPS & TheoQ. & TheoT. & Avg. \\
\midrule
BM25 \citep{su2024bright} & 18.9 & 27.2 & 14.9 & 12.5 & 13.6 & 18.4 & 15.0 & 24.4 & 7.9 & 6.2 & 10.4 & 4.9 & 14.5 \\
Qwen3-Embedding-8B \citep{zhang2025qwen3emb} & 21.0 & 33.0 & 18.4 & 26.1 & 15.7 & 19.4 & 17.3 & 33.8 & 1.2 & 9.4 & 39.2 & 39.3 & 22.8 \\
ReasonIR-8B \citep{shao2025reasonir} & 26.2 & 31.4 & 23.3 & 30.0 & 18.0 & 23.9 & 20.5 & 35.0 & 10.5 & 14.7 & 31.9 & 27.2 & 24.4 \\
RaDeR-7B \citep{das2025rader} & 34.6 & 38.9 & 22.1 & 33.0 & 14.8 & 22.5 & 23.7 & 37.3 & 5.0 & 10.2 & 28.4 & 35.1 & 25.5 \\
Seed-1.5-Embedding \citep{bytedance2025seed15} & 34.8 & 46.9 & 23.4 & 31.6 & 19.1 & 25.4 & 21.0 & 43.2 & 4.9 & 12.2 & 33.3 & 30.5 & 27.2 \\
DIVER-Retriever-4B \citep{long2025diver} & 49.0 & 49.7 & 32.0 & 41.9 & 30.2 & 28.4 & 33.7 & 13.3 & 16.2 & 8.6 & 37.5 & 42.3 & 31.9 \\
ReasonEmbed-Qwen3-4B \citep{chen2025reasonembed} & 55.4 & 54.5 & 34.9 & 46.9 & 34.0 & 36.1 & 37.4 & 34.5 & 13.6 & 11.3 & 41.4 & 45.1 & 37.1 \\
ReasonEmbed-Qwen3-8B \citep{chen2025reasonembed} & 55.5 & 56.6 & 36.2 & 47.4 & 35.3 & 36.6 & 39.1 & 33.6 & 16.4 & 12.5 & 41.4 & 47.2 & 38.1 \\
llama-nv-embed-reasoning-3b \citep{nvidia2026llamanvembed} & 63.4 & 60.2 & \best{39.5} & 45.5 & 32.6 & 34.0 & \best{43.3} & 37.5 & 15.0 & 10.5 & 39.5 & 38.5 & 38.3 \\
\midrule
\multicolumn{14}{@{}l}{\textit{Reasoning at test time (generated text or latent tokens)}} \\
MRE-T1-4B, generated reasoning \citep{forwardai2026mret1} & 55.3 & 56.5 & 32.9 & 48.2 & 33.1 & 34.2 & 37.3 & 35.0 & 35.5 & 16.7 & \best{43.3} & 46.9 & 39.6 \\
CRE-T1-4B, generated reasoning \citep{wang2026cret1} & 57.4 & 54.8 & 30.6 & 48.2 & 33.1 & 36.4 & 35.6 & 14.9 & 31.9 & 11.9 & 41.6 & \best{48.5} & 37.1 \\
AURA-4B, 96 generated tokens \citep{luo2026aura} & 47.5 & 48.6 & 28.3 & 43.5 & 23.8 & 31.2 & 34.6 & 40.9 & 14.2 & \best{17.0} & 43.2 & 43.3 & 34.7 \\
RGLT-8B, latent tokens \citep{zhou2026rglt} & -- & -- & -- & -- & -- & -- & -- & -- & -- & -- & -- & -- & 35.8 \\
SHIFT-8B, latent tokens \citep{luo2026shift} & 54.8 & 49.4 & 32.0 & 42.4 & 26.7 & 35.2 & 34.3 & 14.2 & 14.1 & 7.1 & 26.6 & 35.6 & 31.0 \\
LaSER-8B, latent tokens \citep{laser2026} & 58.0 & 51.8 & 29.0 & 44.1 & 26.0 & 32.9 & 34.5 & 9.2 & 11.7 & 1.6 & 18.7 & 34.0 & 29.3 \\
\midrule
\oursm & \best{69.9} & \best{62.9} & 37.8 & \best{50.6} & \best{38.7} & \best{42.1} & 39.4 & \best{52.0} & \best{36.4} & 15.3 & 40.1 & 48.4 & \best{44.5} \\
\bottomrule
\end{tabular}%
}
\caption{\textbf{\oursm is the strongest retriever on BRIGHT that uses no LLM at test time.} \ndcg per domain with the original queries. Upper block: retrievers that encode the query once. Middle block: models that add reasoning at test time, as generated text or latent tokens. Published results are as reported by their authors, except Qwen3-Embedding-8B, as evaluated by \citet{chen2025reasonembed}; MRE-T1 is self-reported on its model card and RGLT reports only its average. In the LaSER, SHIFT and RGLT papers, Qwen3-Embedding-8B scores 14.0 instead of 22.8, so their rows are not directly comparable with the others. Bold: best per column. TheoQ./TheoT.: TheoremQA questions and theorems.}
\label{tab:bright}
\end{table*}

In addition to ReasonEmbed's release, we build training rows from real questions (Table~\ref{tab:data}). For these rows, we remove every question that matches a BRIGHT query, and we use no BRIGHT gold document as a positive or a negative. Qwen2.5-72B-Instruct \citep{qwen2024qwen25} writes each reasoning text from the question alone, using BRIGHT's reasoning prompt. Appendix~\ref{app:data} gives the matching rules and the negative mining.

\paragraph{Sources.} We use ReasonEmbed's release unchanged \citep{chen2025reasonembed}, which is also the training data of ReasonEmbed-Qwen3-4B. ReasonRank's real StackExchange and MATH questions \citep{liu2025reasonrank} come with passages that an LLM selected after seeing the answer, so we keep a positive only if the annotator scores it at least 3 from the question alone. From the StackExchange data dump \citep{stackexchange2021dump}, we take questions whose accepted answer cites Wikipedia, with the chunks of the cited pages closest to that answer as positives. LeetCode's ``similar questions'' links pair each problem with problems that often share its algorithm, and NuminaMath-CoT \citep{li2024numinamath} gives pairs of competition problems solved with the same technique. Appendix~\ref{app:data} gives each construction in full, including the exclusion of BRIGHT's LeetCode queries and their gold problems.

\paragraph{Relation to the evaluation corpora.} No row is built from a BRIGHT query or a BRIGHT relevance judgment. Some training documents nevertheless come from collections that BRIGHT also searches, namely ReasonEmbed's source documents, mathematics negatives, and LeetCode problems and CodeSearchNet functions \citep{husain2019codesearchnet}. 

\subsection{Benchmarks and Implementation}
\label{sec:setup}

\begin{table*}[!t]
\centering
\footnotesize
\setlength{\tabcolsep}{3.4pt}
\begin{tabular}{@{}l*{13}{c}c@{}}
\toprule
Model & Bitc. & Card. & IOTA & Mon. & Econ. & Law & Pol. & Hist. & Quant & Trav. & Work. & Gen. & HSM & Avg. \\
\midrule
BM25 & 6.2 & 13.4 & 9.7 & 2.8 & 5.8 & 12.7 & 32.7 & 9.2 & 2.5 & 4.6 & 6.2 & 13.3 & 21.2 & 10.8 \\
GritLM-7B & \best{19.1} & 21.7 & 36.6 & 14.7 & 17.2 & 38.3 & 41.4 & 27.3 & 21.6 & 25.0 & 30.8 & 26.9 & 33.4 & 27.2 \\
ReasonIR-8B & 16.3 & 22.9 & 41.7 & 19.6 & 20.0 & 37.9 & 35.4 & 34.3 & 19.5 & 21.4 & 30.0 & 30.3 & 24.7 & 27.2 \\
RaDeR-7B & 14.9 & 18.6 & 19.2 & 21.0 & 22.7 & 33.5 & 32.4 & 25.8 & \best{27.8} & 26.1 & 36.6 & 18.7 & 16.9 & 24.2 \\
SFR-Embedding-Mistral & 17.6 & 28.1 & 37.1 & \best{23.7} & 21.9 & \best{40.8} & 44.9 & 32.4 & 16.8 & \best{29.7} & 31.6 & 31.7 & 33.5 & 30.0 \\
E5-Mistral-7B & 16.3 & \best{35.7} & 41.7 & 20.0 & 25.0 & 34.0 & 47.9 & 28.7 & 13.8 & 28.3 & 32.9 & 33.5 & 37.7 & 30.4 \\
DIVER-Retriever-4B & 17.4 & 29.3 & 38.2 & 20.3 & 27.8 & 40.4 & 45.5 & 34.5 & 27.2 & 26.8 & 42.6 & 35.6 & 31.0 & 32.0 \\
\oursm & 16.1 & 33.0 & \best{42.6} & 16.8 & \best{39.3} & 34.8 & \best{56.0} & \best{40.9} & 21.3 & 21.1 & \best{52.3} & \best{36.6} & \best{39.6} & \best{34.7} \\
\bottomrule
\end{tabular}
\caption{\textbf{\oursm leads on TEMPO, with the best average and the best result on seven of the thirteen domains.} \ndcg with the original queries and TEMPO's official protocol (1,730 questions). Published rows as reported by the TEMPO authors \citep{tempo2026}. Bitc., Card., Mon.: Bitcoin, Cardano, Monero; Pol.: Politics; Hist.: History; Quant: Quantitative Finance; Trav.: Travel; Work.: Workplace; Gen.: Genealogy; HSM: History of Science and Mathematics. Bold: best per column.}
\label{tab:tempo}
\end{table*}

\paragraph{Benchmarks.} \textbf{BRIGHT} \citep{su2024bright} has 1,384 queries in twelve domains: seven StackExchange sites, two coding domains (LeetCode and Pony) and three mathematics domains (AoPS, TheoremQA questions and TheoremQA theorems), each with its own corpus of 7.9K to 414K documents. We mask each query's excluded documents and report \ndcg with the evaluation code of FlagEmbedding \citep{xiao2024cpack}, BRIGHT's short task instructions and inputs of up to 8,192 tokens. \textbf{TEMPO} \citep{tempo2026} has 1,730 StackExchange questions that require temporal reasoning, in 13 domains, over 1.65M documents. We follow its official protocol. \textbf{R2MED} \citep{li2025r2med} has 876 queries in eight tasks, and we follow ReasonEmbed's protocol for it \citep{chen2025reasonembed}. \textbf{BRIGHT-Pro} \citep{zhao2026brightpro} re-annotates 739 of BRIGHT's StackExchange queries with expert-collected evidence, of which 76\% are web documents added to BRIGHT's corpora. We use its static protocol and evaluation code and report its primary metric, $\alpha$-nDCG@25.

\paragraph{Protocol.} BRIGHT has no development split, and TEMPO, R2MED and BRIGHT-Pro played no role in designing \ours. We use the original queries without LLM-generated reasoning and compare with published retriever-only results. Our evaluation reproduces the released ReasonEmbed-Qwen3-4B at 37.17 \ndcg against the published 37.1. Paired comparisons use a two-sided sign test over the questions whose \ndcg differs, without correction for multiple comparisons.

\paragraph{Implementation.} \oursm starts from Qwen3-4B \citep{yang2025qwen3} fine-tuned on MS MARCO \citep{bajaj2016msmarco}, the starting checkpoint that ReasonEmbed released, which scores 19.2 \ndcg on BRIGHT. We keep ReasonEmbed's settings: last-token pooling, $\tau=0.02$, one positive and 15 negatives per query, 512-token queries and documents, and one epoch of 1,442 steps on 8 H100 GPUs (4 h 41 min). The teacher reads up to 1,024 tokens of the reasoning text. The 8B teacher starts from Qwen3-8B fine-tuned on MS MARCO and is trained on the ReasonEmbed, ReasonRank and NuminaMath rows (43.1 \ndcg on BRIGHT). Appendix~\ref{app:impl} lists all settings.

\section{Results}
\label{sec:results}

\subsection{Main Results}
\label{sec:res-ret}

\paragraph{Observation 1: With the original query, \oursm outperforms every retriever we compare on BRIGHT, including those that reason at test time.} In Table~\ref{tab:bright}, we find that it reaches 44.5 \ndcg, 6.2 points above llama-nv-embed-reasoning-3b, the strongest published model that encodes the query once, and 4.9 points above MRE-T1, the strongest model that generates reasoning before retrieval (middle block). The gain is spread across domains, with the best score on seven of the twelve. In particular, against ReasonEmbed-Qwen3-4B, which shares its backbone and part of its training data, it leads by 7.4 points and is significantly better on nine domains ($p<0.05$), ranking 553 questions better and 185 worse overall ($p<10^{-40}$).

\begin{table}[!t]
\centering
\scriptsize
\setlength{\tabcolsep}{2.3pt}
\begin{tabular}{@{}l*{7}{c}c@{}}
\toprule
Model & Bio. & Earth. & Econ. & Psy. & Rob. & Stack. & Sus. & Avg. \\
\midrule
BM25 & 41.9 & 49.1 & 40.2 & 30.6 & 39.2 & 40.2 & 40.7 & 40.3 \\
ReasonIR-8B & 42.6 & 52.2 & 34.9 & 35.6 & 40.9 & 45.7 & 35.1 & 41.0 \\
Qwen3-Emb.-8B & 52.7 & 58.6 & 46.0 & 46.6 & 48.4 & 52.8 & 41.0 & 49.5 \\
RTriever-4B & 63.1 & 64.7 & 53.6 & 50.1 & 49.2 & 52.7 & 53.9 & 55.3 \\
DIVER-4B-1020 & 72.8 & 72.1 & 61.9 & 59.9 & 56.7 & 63.8 & 58.8 & 63.7 \\
BGE-Reasoner-8B & 73.5 & 74.6 & 66.0 & 65.5 & 64.7 & 67.7 & 63.8 & 68.0 \\
ReasonEmbed-4B$^{\ddagger}$ & 75.5 & 77.0 & 65.4 & 65.8 & 65.9 & 69.5 & 66.0 & 69.3 \\
\oursm & \best{79.8} & \best{80.0} & \best{70.5} & \best{70.1} & \best{69.9} & \best{72.3} & \best{67.2} & \best{72.8} \\
\bottomrule
\end{tabular}
\caption{\textbf{\oursm is the best retriever on all seven BRIGHT-Pro domains.} $\alpha$-nDCG@25 with the original queries and BRIGHT-Pro's static protocol and evaluation code (739 questions). Published rows as reported by \citet{zhao2026brightpro} (BGE-Reasoner-8B: BGE-Reasoner-Embed-Qwen3-8B); $^{\ddagger}$our run of the official code. Bold: best per column.}
\label{tab:brightpro}
\end{table}

\begin{table}[!t]
\centering
\footnotesize
\setlength{\tabcolsep}{5pt}
\begin{tabular}{@{}lcc@{}}
\toprule
Model & New evidence & BRIGHT gold \\
\midrule
BGE-Reasoner-8B & 67.0 & 52.1 \\
ReasonEmbed-Qwen3-4B & 69.0 & 52.6 \\
\oursm & \best{73.6} & \best{53.1} \\
\bottomrule
\end{tabular}
\caption{\textbf{\oursm's lead on BRIGHT-Pro comes from the newly collected expert evidence.} $\alpha$-nDCG@25 on each part of BRIGHT-Pro's gold, with the other part removed from the ranking: the web documents that BRIGHT-Pro's experts added, and the gold that BRIGHT-Pro kept from BRIGHT.}
\label{tab:bpsplit}
\end{table}

\paragraph{Observation 2: \oursm also leads on TEMPO and BRIGHT-Pro benchmarks} (both played no role in its design). In Table~\ref{tab:brightpro}, we find that it leads on all seven BRIGHT-Pro domains, and Table~\ref{tab:bpsplit} shows where the lead comes from. On the web documents that BRIGHT-Pro's experts added, it scores 73.6 against 69.0 for ReasonEmbed-Qwen3-4B, while on the gold documents kept from BRIGHT the two are within one point. The advantage therefore does not depend on BRIGHT's own labels. On TEMPO, whose questions require temporal reasoning, \oursm averages 2.7 points above the best published retriever and leads on seven of the thirteen domains (Table~\ref{tab:tempo}). On R2MED it is on par with ReasonEmbed-Qwen3-8B over all eight tasks and with ReasonEmbed-Qwen3-4B over the seven medical tasks, without BRIGHT's Biology task (Table~\ref{tab:ood}).

\begin{figure*}[!t]
\centering
\includegraphics[width=0.85\textwidth]{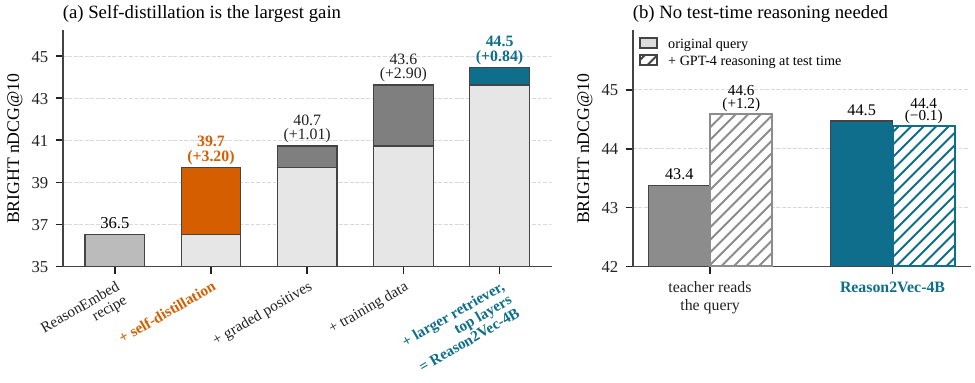}
\caption{\textbf{Self-distillation gives the largest gain; \oursm matches the query-teacher variant given GPT-4's reasoning.} BRIGHT \ndcg: (a) cumulative scores as training steps are added to ReasonEmbed's recipe, summed by kind in their original order. (b) Original queries versus GPT-4 reasoning, a diagnostic outside our protocol. Details: Tables~\ref{tab:ablation} and~\ref{tab:diag}.}
\label{fig:ablation}
\end{figure*}

\subsection{What Each Training Signal Adds}
\label{sec:res-ablation}

\paragraph{Observation 3: Self-distillation adds the largest share of the gain over ReasonEmbed's recipe, and both parts of its teacher contribute to it.} In Figure~\ref{fig:ablation}a, we add the training signals to ReasonEmbed's recipe one at a time, each step a full training run in the order we developed them. We find that the two self-distillation steps add 3.20 of the 7.95 points. The first, the query teacher, mainly helps the coding domains, while the second, which gives the teacher the reasoning text, adds 1.63 points and raises all seven StackExchange domains, whose questions, like the one in Figure~\ref{fig:motivation}a, leave the relevant principle unstated. The reasoning text still matters in the final recipe. Retraining it with a query teacher, which we call the \emph{query-teacher variant}, lowers BRIGHT from 44.47 to 43.37 (Figure~\ref{fig:ablation}b; $p<10^{-5}$). Because this variant's 8B teacher was itself trained with the reasoning teacher, the drop likely understates what the reasoning text contributes.

\paragraph{Observation 4: Learning from the reasoning during training is worth as much as reading GPT-4's reasoning at test time.} As a diagnostic outside our protocol, we replace the query with BRIGHT's GPT-4 reasoning \citep{su2024bright} (Figure~\ref{fig:ablation}b; Table~\ref{tab:diag}). We find that it raises the query-teacher variant by 1.22 points, to the level that \oursm reaches with the original query, and the two differ on 752 queries, split 382 to 370 ($p=0.69$). In contrast, \oursm gains less from the same reasoning. On the StackExchange domains, where the reasoning teacher helped most, GPT-4's gain falls from $+1.84$ for the query-teacher variant to $+0.62$ for \oursm, and on the coding domains it falls by almost half. \oursm has learned in training much of what the reasoning text adds at test time.
\label{sec:res-diag}

\subsection{Where the Reasoning Teacher Helps}
\label{sec:analysis}

\begin{table}[t]
\centering
\footnotesize
\setlength{\tabcolsep}{3pt}
\resizebox{\columnwidth}{!}{%
\begin{tabular}{@{}lccc@{}}
\toprule
& \multicolumn{3}{c}{GPT-4's reasoning changes ReasonEmbed by} \\
\cmidrule(l){2-4}
Training change & $\geq{+}10$ (272) & within 10 (909) & $\leq{-}10$ (203) \\
\midrule
+ query teacher & $+1.9$ & $+1.6$ & $+2.0$ \\
+ graded positives & $+1.7$ & $+0.6$ & $+1.8$ \\
+ reasoning teacher & $\mathbf{+4.9}$ & $+0.5$ & $+0.4$ \\
\midrule
\oursm over query-teacher variant & $\mathbf{+2.3}$ & $+0.6$ & $+0.5$ \\
\bottomrule
\end{tabular}%
}
\caption{\textbf{The reasoning teacher helps on the questions where reasoning helps.} Mean per-question change in BRIGHT \ndcg from each step of Figure~\ref{fig:ablation}a and from \oursm over its query-teacher variant, by how much GPT-4's reasoning at test time changes ReasonEmbed-Qwen3-4B's score (a diagnostic grouping).}
\label{tab:where}
\end{table}

To see on which questions the reasoning teacher helps, we group BRIGHT's questions by how much GPT-4's reasoning, given at test time, changes the score of ReasonEmbed-Qwen3-4B, a retriever trained without our signals (Table~\ref{tab:where}).


\paragraph{Observation 5: The reasoning teacher helps on the questions where reasoning is useful.} On the 272 questions that GPT-4's reasoning helps, giving the teacher the reasoning text adds 4.9 points on average (132 better, 49 worse; $p<10^{-9}$). The other questions gain at most half a point. A fifth of BRIGHT thus carries three quarters of the gain. The final recipe shows the same pattern against the query-teacher variant on the StackExchange and coding domains, while only 41 of the 272 questions are from mathematics. Two other training steps do not show this pattern. The query teacher gives a gain of similar size but spreads it almost evenly over the three groups of questions (Table~\ref{tab:where}). Graded positives help the questions that reasoning hurts as much as those that reasoning helps. Thus, the reasoning teacher mainly helps the same questions that explicit reasoning helps at test time, but the retriever needs only the original query.

\subsection{\oursm inside a Search Agent}
\label{sec:res-agent}

\begin{table}[!t]
\centering
\footnotesize
\setlength{\tabcolsep}{2.5pt}
\resizebox{\columnwidth}{!}{%
\begin{tabular}{@{}llccc@{}}
\toprule
System & Agent LLM & BRIGHT & TEMPO & R2MED \\
\midrule
NVIDIA, retriever alone & -- & 38.3 & -- & -- \\
NVIDIA, with agent & gpt-oss-120b & 41.3 & -- & -- \\
NVIDIA, with agent & Claude Opus 4.5$^{\dagger}$ & 50.8 & -- & -- \\
\midrule
\oursm alone & -- & 44.4 & 34.6 & 43.2 \\
\oursm + agent searches & gpt-oss-120b & 46.3 & 36.4 & 48.1 \\
\oursm + agent searches & MiniMax-M2.5 & \best{47.0} & 36.4 & \best{49.8} \\
\bottomrule
\end{tabular}%
}
\caption{\textbf{With the same open-weight LLM, an agent built on \oursm outperforms NVIDIA's agentic pipeline.} \ndcg on all questions with the original queries. NVIDIA: its agentic retrieval pipeline on llama-nv-embed-reasoning-3b, as reported by \citet{esfandiarpoor2026agentic}; $^{\dagger}$closed model. \oursm: our agent setup, in which \oursm ranks the corpus with the question and the agent's searches (Equation~\ref{eq:fusion}). Bold: best with an open-weight LLM. Per-domain results are in Appendix~\ref{app:agents}.}
\label{tab:agents}
\end{table}

An LLM agent can still help \oursm by searching, that is, by writing new queries about what the question needs. We let \oursm rank the whole corpus with the question and the agent's searches $a_1,\dots,a_m$:
\begin{equation}
S(d)=s(q,d)+\frac{1}{m}\sum_{j=1}^{m}s(a_j,d),
\label{eq:fusion}
\end{equation}
which gives the question half of the weight and needs no tuned parameter. We run two open-weight agents: gpt-oss-120b \citep{openai2025gptoss}, which only searches, and MiniMax-M2.5 \citep{minimax2026m25} in NVIDIA's released agent design \citep{nvidia2026nemoagentic}; their instructions were fixed on part of BRIGHT (Appendix~\ref{app:agents-setup}).

\paragraph{Observation 6: An LLM agent's searches contribute to \oursm, and most of the agent's lead over NVIDIA's pipeline comes from \oursm itself.} In Table~\ref{tab:agents}, we find that the searches improve the ranking on all three benchmarks, with $p<10^{-4}$ on each for gpt-oss-120b. On BRIGHT they help more on the eight domains that played no role in the agent's instructions than on the four that did (+2.3 against +1.0), so tuning the instructions does not explain the gain. With the same LLM, the agent built on \oursm outperforms NVIDIA's agentic pipeline by 5.0 points, while \oursm alone already exceeds NVIDIA's full open-weight pipeline.

\section{Conclusion}
\label{sec:conclusion}
We introduced \ours, a training method that lets a dense retriever learn from LLM reasoning, so that it needs no LLM at test time. With the original query, \oursm leads the published retrievers on BRIGHT, TEMPO and BRIGHT-Pro, and on BRIGHT it matches the query-teacher variant given GPT-4's reasoning at test time. A retriever can be its own privileged teacher wherever training data holds text that test-time inputs lack, such as a deep-research agent's later reasoning (Appendix~\ref{app:dr}).

\section*{Limitations}
Our agent LLMs are open-weight: with Claude Opus 4.5, a closed model that we did not run, NVIDIA's pipeline reaches 50.8 \ndcg on BRIGHT \citep{esfandiarpoor2026agentic}, above all of our open-weight configurations. The agent's gain also comes with an LLM loop around \oursm's single encoder pass: our MiniMax-M2.5 agent takes a median of 173 seconds per BRIGHT question on four H100 GPUs, in line with the cost gap between LLMs and embedding models measured by \citet{elassadi2026dilemma}. On R2MED's seven medical tasks, \oursm is on par with ReasonEmbed-Qwen3-4B (39.81 against 39.54) and below ReasonEmbed-Qwen3-8B (41.63); its parity with ReasonEmbed-Qwen3-8B over all eight tasks comes from the Biology task, which R2MED takes from BRIGHT. The LeetCode relation data targets a relation that only BRIGHT evaluates among our benchmarks: without it the recipe scores 42.8 on BRIGHT, and it changes TEMPO by $-0.04$ and R2MED by $-0.05$. Part of the training data overlaps with the BRIGHT corpora (Section~\ref{sec:data}). Letting the agent rank documents itself is the stronger role on TEMPO and R2MED and ties with searching on BRIGHT (Appendix~\ref{app:agents}). In deep research, our self-distilled retriever matches but does not exceed AgentIR-4B inside the agent (Appendix~\ref{app:dr}).

\bibliography{sred}

\appendix

\section{Implementation Details}
\label{app:impl}
Table~\ref{tab:hparams} lists the training settings of \oursm and the deep-research retriever of Appendix~\ref{app:dr}. We train the lower 28 of \oursm's 36 layers with LoRA \citep{hu2022lora}, and the top eight in full as $W=W_0+0.1\,\Delta$, with $\Delta$ initialized at zero. Each batch comes from one domain file; the released LeetCode and Pony files keep their own group and batch sizes. Graded-positive sampling (Section~\ref{sec:graded}) covers 450,979 positives of 46,342 rows. Positives whose grade tokens hold less than half of the probability mass keep the mean weight of their row.

\begin{table}[!ht]
\centering
\footnotesize
\setlength{\tabcolsep}{3pt}
\begin{tabular}{@{}lp{4.2cm}@{}}
\toprule
\multicolumn{2}{@{}l}{\textit{\oursm (BRIGHT, TEMPO, R2MED, BRIGHT-Pro)}} \\
\midrule
Start checkpoint & Qwen3-4B fine-tuned on MS MARCO (ReasonEmbed's release) \\
Pooling, temperature & last token, $\tau=0.02$ \\
Group, batch & 1 positive + 15 negatives; 8 queries per device, 8 H100 GPUs \\
Lengths & 512-token queries and passages; teacher reads up to 1,024 tokens \\
Optimization & learning rate $10^{-4}$, 10\% warm-up, linear decay, one epoch (1,442 steps) \\
Loss schedule & reasoning-intensity weighting ($\kappa=5$) and both distillation terms from step 100 \\
Trained parameters & LoRA (rank 32, $\alpha=64$, all projections) on layers 1--28; layers 29--36 in full as $W_0+0.1\,\Delta$ \\
Training time & 4 h 41 min on 8 H100 GPUs \\
\midrule
\multicolumn{2}{@{}l}{\textit{\oursag (BrowseComp-Plus)}} \\
\midrule
Start checkpoint & Qwen3-Embedding-4B \\
Data & AgentIR's 5,238 rows (249 trajectories) \\
Recipe & AgentIR's: LoRA rank 16, $\alpha=64$, dropout 0.1; learning rate $10^{-4}$; two epochs; 4 queries per step, gradient accumulation 2; 1 positive + 7 negatives; $\tau=0.01$; last token \\
Lengths & queries 8,192 tokens, passages 4,096; privileged text up to 1,024 \\
Self-distillation & pooled teacher, weight one after 50 optimizer steps \\
Final model & uniform weight average of three runs (recipe alone, regraded labels, self-distillation) \\
\bottomrule
\end{tabular}
\caption{Training settings.}
\label{tab:hparams}
\end{table}

\section{Training Data Details}
\label{app:data}

This section completes Section~\ref{sec:data} with the construction of each source in Table~\ref{tab:data}.

\begin{table}[!t]
\centering
\footnotesize
\setlength{\tabcolsep}{3pt}
\begin{tabular}{@{}lrp{2.8cm}@{}}
\toprule
Source & Rows & Relevant documents \\
\midrule
ReasonEmbed (released) & 81,659 & LLM-labelled; synthetic queries \\
ReasonRank (cleaned) & 4,008 & LLM-labelled; re-checked from the question \\
StackExchange answers & 2,430 & Wikipedia pages cited by the accepted answer \\
LeetCode similar problems & 927$\times$3 & LeetCode's ``similar questions'' links \\
NuminaMath pairs & 160 & problems solved with the same technique \\
\midrule
Total & 91,038 & 12 BRIGHT domains \\
\bottomrule
\end{tabular}
\caption{Training data of \oursm (rows per epoch). A row is a query with its positives, hard negatives and a reasoning text; the LeetCode rows are repeated three times per epoch.}
\label{tab:data}
\end{table}

\paragraph{Rules for all built rows.} Three rules apply to every row built from real questions. (i) A question is removed if it matches a BRIGHT query exactly, contains half of a BRIGHT query's 13-grams, or is judged the same question by gpt-oss-120b \citep{openai2025gptoss} against its five nearest BRIGHT queries. (ii) Every BRIGHT gold document is removed from positives and negatives. (iii) The reasoning text is written by Qwen2.5-72B-Instruct from the question alone with BRIGHT's reasoning template (ReasonEmbed's texts were written by GPT-4.1-mini). Except for LeetCode, negatives are mined with gte-Qwen2-7B-instruct \citep{li2023gte} and kept only if ReasonEmbed's annotator \citep{chen2025reasonembed} scores them 1 or 2 out of 5, and 20\% of each source's questions are held out.

\paragraph{ReasonEmbed.} We use the release unchanged. Its queries were generated by Qwen2.5-72B-Instruct, and its candidates were labelled by a distilled Qwen3-8B annotator \citep{chen2025reasonembed}.

\paragraph{ReasonRank questions.} ReasonRank's training data \citep{liu2025reasonrank} uses real questions from six StackExchange sites and MATH problems, with passages selected by an LLM that saw the gold answer. Rule (i) removes 284 questions. Because the selection saw the answer, we keep a positive only if the annotator, reading the question alone, scores it at least 3 (33--43\% pass), and we remove positives that restate the query's own problem. This leaves 4,008 rows in eight BRIGHT domains.

\paragraph{StackExchange answers that cite Wikipedia.} From the StackExchange data dump \citep{stackexchange2021dump}, we take questions of five sites (Biology, Earth Science, Economics, Psychology, Robotics) whose accepted answer cites Wikipedia. The query is the title and body. The positives are the 100-word chunks of the cited pages closest to the accepted answer under TF-IDF, kept if the annotator scores them at least 3 from the question alone. Negatives come from pages cited by other questions of the same site. Questions citing a page that holds a BRIGHT gold document are dropped.

\paragraph{LeetCode similar problems.} LeetCode links each problem to ``similar questions'', which are often solved with the same algorithm or data structure. We join two public LeetCode collections that provide these links and Python solutions. The query is a problem statement, and the positives are its linked problems, each with its statement and solution. We exclude all 142 BRIGHT LeetCode queries, their 216 gold problems, and any problem sharing half of its 13-grams with them. Negatives are the 15 documents an earlier \oursm checkpoint ranks highest among 414K LeetCode problems and CodeSearchNet functions \citep{husain2019codesearchnet}.

\paragraph{NuminaMath technique pairs.} From NuminaMath-CoT \citep{li2024numinamath} we pair competition problems with problems whose solutions use the same technique, as rated by both the annotator and gpt-oss-120b, and we drop restatements of the same problem.

\section{Ablation and Diagnostic Tables}
\label{app:ablation}
Tables~\ref{tab:ablation} and~\ref{tab:diag} give the exact numbers behind Figure~\ref{fig:ablation}, with averages over the StackExchange, coding and mathematics domains.

\begin{table}[!ht]
\centering
\footnotesize
\setlength{\tabcolsep}{2.2pt}
\resizebox{\columnwidth}{!}{%
\begin{tabular}{@{}lcccc@{}}
\toprule
Training & StackEx. & Coding & Math & All \\
\midrule
Start (MS MARCO) & 19.1 & 21.2 & 18.0 & 19.17 \\
ReasonEmbed recipe, data & 41.8 & 23.1 & 33.2 & 36.52 \\
+ self-distill. (query) & 41.6 & 34.3 & 32.4 & 38.09 \\
+ graded positives & 43.2 & 34.4 & 32.7 & 39.10 \\
+ self-distill. (reasoning) & 45.6 & 35.2 & 33.1 & 40.73 \\
+ ReasonRank, NuminaMath & 47.1 & 33.5 & 33.2 & 41.37 \\
+ StackExchange rows & 48.4 & 30.8 & 34.4 & 41.95 \\
+ 8B teacher & 48.6 & 33.9 & 33.9 & 42.50 \\
+ top 8 layers in full & 48.9 & 35.6 & 33.4 & 42.79 \\
+ LeetCode rows (\oursm) & 48.8 & \textbf{44.2} & 34.6 & \textbf{44.47} \\
\midrule
\oursm, teacher reads query & 47.6 & 43.3 & 33.4 & 43.37 \\
\bottomrule
\end{tabular}%
}
\caption{\textbf{Both halves of the self-distillation add to BRIGHT.} Components added one at a time, each step a full training run (\ndcg, averages over the StackExchange, coding and mathematics domains). Self-distill.\ (query) and (reasoning): the teacher of Section~\ref{sec:teacher} reads the query, then the privileged reasoning text. Last row: the final recipe retrained with the teacher reading the query.}
\label{tab:ablation}
\end{table}

\begin{table}[!ht]
\centering
\footnotesize
\setlength{\tabcolsep}{2.6pt}
\resizebox{\columnwidth}{!}{%
\begin{tabular}{@{}lcccccc@{}}
\toprule
& \multicolumn{2}{c}{Query input} & \multicolumn{4}{c}{Gain from GPT-4's reasoning} \\
\cmidrule(lr){2-3}\cmidrule(l){4-7}
Model & Original & GPT-4 & All & StackEx. & Coding & Math \\
\midrule
\shortstack[l]{Final recipe\\(query teacher)} & 43.37 & 44.59 & $+1.22$ & $+1.84$ & $+2.85$ & $-1.29$ \\
\shortstack[l]{\oursm\\(reasoning teacher)} & 44.47 & 44.38 & $-0.08$ & $+0.62$ & $+1.53$ & $-2.81$ \\
\shortstack[l]{ReasonEmbed\\Qwen3-4B} & 37.17 & 38.55 & $+1.39$ & $+2.67$ & $+2.15$ & $-2.13$ \\
\bottomrule
\end{tabular}%
}
\caption{\textbf{With the original query, \oursm matches the query-teacher variant given GPT-4's reasoning.} BRIGHT \ndcg with original queries or GPT-4 reasoning as input, with gains averaged over domain groups. The query-teacher variant is the final recipe with a query teacher. This is a diagnostic; our evaluation protocol uses original queries only.}
\label{tab:diag}
\end{table}

\section{More Results Beyond BRIGHT}
\label{app:ood}

\begin{table*}[!t]
\centering
\footnotesize
\setlength{\tabcolsep}{3.1pt}

\resizebox{\textwidth}{!}{%
\begin{tabular}{@{}l*{8}{c}cc@{}}
\toprule
\multicolumn{11}{@{}l}{\textit{R2MED} (8 tasks, 876 questions; its Biology task is BRIGHT's Biology domain)} \\
Model & Biology & Bioinf. & Med.\,Sci. & MedXpertQA & MedQA & PMC-Treat. & PMC-Clin. & IIYi-Clin. & Avg. & Avg. w/o Bio. \\
\midrule
BM25 & 19.19 & 21.55 & 19.68 & 0.66 & 2.55 & 23.69 & 21.66 & 12.02 & 15.13 & 14.54 \\
NV-Embed-v2 & 27.15 & 50.10 & 47.81 & 10.90 & 16.72 & 44.05 & \best{39.91} & 14.81 & 31.43 & 32.04 \\
Qwen3-Embedding-8B & 21.37 & 50.15 & 46.65 & 18.91 & 27.06 & 48.76 & 37.29 & \best{23.60} & 34.22 & 36.06 \\
RaDeR-7B & 36.02 & 53.58 & 50.32 & 15.41 & 20.31 & 49.94 & 34.31 & 21.83 & 35.19 & 35.10 \\
DIVER-Retriever-4B & 39.27 & 51.68 & 50.81 & 13.94 & 16.10 & 38.56 & 24.69 & 22.81 & 32.23 & 31.23 \\
ReasonEmbed-Qwen3-4B & 52.45 & 64.28 & 62.58 & 20.83 & 26.21 & 48.03 & 32.50 & 22.38 & 41.16 & 39.54 \\
ReasonEmbed-Qwen3-8B & 54.01 & \best{66.33} & \best{67.64} & 20.93 & \best{27.96} & \best{51.38} & 33.76 & 23.43 & 43.18 & \best{41.63} \\
\oursm & \best{67.28} & 63.21 & 62.70 & \best{21.82} & 27.31 & 47.77 & 33.71 & 22.14 & \best{43.24} & 39.81 \\
\bottomrule
\end{tabular}%
}

\caption{\textbf{Per-task results on R2MED.} \ndcg, original queries, ReasonEmbed's protocol. Published rows as reported by \citet{chen2025reasonembed}; the average without Biology is computed from the published per-task results. Bold: best per column.}
\label{tab:ood}
\end{table*}

On TEMPO (Table~\ref{tab:tempo}), \oursm's largest margins over the best published model in each domain are on Economics (+11.5), Workplace (+9.7), Politics (+8.1) and History (+6.4). It trails by 2.7 to 8.6 points on three of the four cryptocurrency domains and on Law, Quantitative Finance and Travel. On R2MED, it leads on Biology and MedXpertQA (Table~\ref{tab:ood}). For BRIGHT-Pro, our run of BGE-Reasoner-Embed-Qwen3-8B with the official code scores 67.9, against the published 68.0 in Table~\ref{tab:brightpro}; Table~\ref{tab:bpsplit} gives its results on the added web evidence and retained BRIGHT gold.

\section{Agents on Top of \oursm}
\label{app:agents}

We compare two uses of the same agent trajectories: letting \oursm rank documents with the agent's searches, or taking the agent's own ranking.

\subsection{Agent Setup and the Two Roles}
\label{app:agents-setup}
The \emph{search} ranking combines the question and the agent's searches with Equation~\eqref{eq:fusion}. Without searches, it uses \oursm's ranking of the question alone. The \emph{judge} ranking is the agent's own top ten. We also combine the two rankings by reciprocal rank fusion (RRF) \citep{cormack2009rrf}, with the judge's list contributing one vote.

\paragraph{Search-only agent.} We run gpt-oss-120b \citep{openai2025gptoss} in the BrowseComp-Plus tool loop \citep{chen2025browsecompplus}. Its \texttt{search} tool returns \oursm's top ten results (512 tokens each), and \texttt{get\_document} opens a document. The instruction asks for the theories, mechanisms or techniques an expert would need, with at most ten searches and without answering the question. For coding and mathematics, it also states BRIGHT's relevance definitions. This agent returns no ranking.

\paragraph{Full agent.} NVIDIA's released design provides \texttt{think}, \texttt{retrieve} (20 new documents per call, each cut to 2,000 characters) and \texttt{final\_results} (exactly ten documents), and shows \oursm's top 20 for the question in the first message. We run it with MiniMax-M2.5 \citep{minimax2026m25} and make three changes, chosen on 240 BRIGHT pilot questions. The agent must search at least ten times before submitting its final results; its instruction states the domain's relevance definition; and \texttt{get\_document} returns up to 12,000 characters. We write each definition once from the benchmark's task description. For BRIGHT's StackExchange domains, it asks for documents an expert would cite for the principle underlying the answer. We also run this design unchanged with Qwen3.8-27B \citep{qwen2026qwen38} on all three benchmarks.

\paragraph{Evaluation.} The search--judge comparisons use the 1,144 BRIGHT questions outside the pilot, and all TEMPO and R2MED questions (Table~\ref{tab:svj}); Table~\ref{tab:agentdomains} gives per-domain results on all questions. In every agent, we mask excluded documents and replace document identifiers with random codes, since BRIGHT's filenames group documents collected for the same question. Re-encoding the corpora in the agent setup reproduces \oursm's official averages within 0.1 points, and individual domains within 0.2 on BRIGHT and 0.7 on TEMPO.

\subsection{Searching and Judging}
\label{app:svj}

\paragraph{Searching helps with every agent.} The gains in Section~\ref{sec:res-agent} extend to Qwen3.8-27B: its searches raise \oursm to 36.95 on TEMPO (565 questions better, 338 worse) and 51.65 on R2MED (372 better, 129 worse; $p<10^{-13}$ for both). The gains from gpt-oss-120b are also consistent across questions on these benchmarks: 539 improve and 370 decline on TEMPO, and 317 improve and 173 decline on R2MED. A second BRIGHT run of gpt-oss gives 46.20, close to the first run's 46.29. On domains with at least 30 questions, the largest search-ranking losses against \oursm alone are 2.7 points for MiniMax-M2.5, 3.5 for Qwen3.8-27B (TEMPO's Bitcoin), and 5.5 for gpt-oss (TEMPO's Law).

\begin{figure}[!ht]
\centering
\includegraphics[width=\columnwidth]{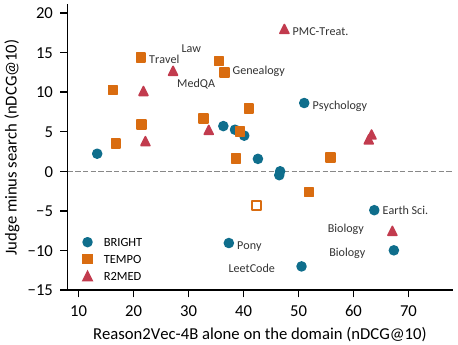}
\caption{\textbf{The judge's margin over searching shrinks as the retriever gets stronger.} Judge minus search \ndcg by domain: BRIGHT (12, held-out questions), TEMPO (13), R2MED (8); MiniMax-M2.5 in NVIDIA's design. The $x$-axis is \oursm alone in this agent setup, within 0.22 points per domain of Table~\ref{tab:agentdomains}. Hollow: IOTA (10 questions). The two Biology points use the same questions. Spearman correlation over all 33 domains: $-0.52$ ($p=0.002$).}
\label{fig:svj}
\end{figure}

\paragraph{On BRIGHT, the roles have similar averages but different failures.} Both MiniMax-M2.5 rankings improve on \oursm alone: search improves 344 questions and hurts 220 ($p<10^{-6}$), while judge improves 385 and hurts 298 ($p<10^{-3}$). Neither consistently beats the other per question (346 against 338). Their domain effects differ sharply (Figure~\ref{fig:svj}): searching gains most on Pony (+17.0), while judging gains on Robotics (+8.9), Psychology (+8.4) and Economics (+7.4). Judging loses 14.7 points on LeetCode, 5.7 on Biology and 2.8 on Earth Science, three of \oursm's four strongest domains. RRF reaches 47.69 overall but retains much of the LeetCode loss ($-9.1$).

Qwen3.8-27B shows the same pattern. The two rankings are almost evenly split per question (362 against 361), but the judge loses on Biology ($-10.0$), LeetCode ($-11.6$) and Earth Science ($-2.6$). Searching loses at most 1.3 points on a BRIGHT domain.

\paragraph{On TEMPO and R2MED, judging is stronger.} MiniMax-M2.5's judge beats its search ranking on TEMPO (42.29 against 36.41; 795 questions better, 419 worse, $p<10^{-26}$) and R2MED (56.18 against 49.80; 361 better, 202 worse, $p<10^{-10}$). Its largest gains over \oursm alone are on MedQA (+26.7), PMC-Treatment (+23.9), MedXpertQA (+19.9), Genealogy (+20.1) and Travel (+16.2). These tasks often require checking a specific diagnosis, treatment or time period against the document. The instruction states each benchmark's relevance definition, while the retriever receives only its task instruction. The exceptions are R2MED's Biology task, which uses BRIGHT's Biology questions, and TEMPO's ten-question IOTA domain; on both, the judge falls below \oursm alone.

Qwen3.8-27B confirms the pattern (Table~\ref{tab:svj}): its judge beats search on TEMPO (848 questions better, 463 worse, $p<10^{-25}$) and R2MED (436 better, 205 worse, $p<10^{-19}$). Its largest gains over \oursm alone are on MedQA (+40.7) and MedXpertQA (+29.3). Biology remains an exception: judging loses 7.4 points there, while searching gains 6.0.

\paragraph{Judging also improves the selection of documents.} Recall@10 ignores the order within the top ten. MiniMax-M2.5's judge improves this metric over search on TEMPO (52.34 against 42.76; 545 questions better, 140 worse) and R2MED (64.34 against 57.36; 207 better, 73 worse). Qwen3.8-27B shows the same pattern (Table~\ref{tab:svj}). On BRIGHT, MiniMax-M2.5's rankings are close (50.73 against 51.49; 167 better, 203 worse, $p=0.07$). The judge's advantage on TEMPO and R2MED therefore includes which documents enter the top ten.

\paragraph{The judge helps more where the retriever is weaker.} Figure~\ref{fig:svj} relates MiniMax-M2.5's judge-minus-search margin to \oursm's own score in each domain. Their Spearman correlation is $-0.52$ across all 33 domains ($p=0.002$). Within BRIGHT, TEMPO and R2MED, the correlations are $-0.43$, $-0.58$ and $-0.40$, respectively; only TEMPO's is significant at $p<0.05$. Using Recall@10 margins gives correlations of $-0.63$, $-0.56$ and $-0.64$.

On BRIGHT's Biology and LeetCode domains, the judge's Recall@10 is below \oursm's own (71.2 against 75.4, and 49.1 against 60.9), while search reaches 81.0 on Biology. Pony and Psychology are the main exceptions to the overall trend. We find little association between the judge's margin and how often the agent opens full documents (Spearman $-0.03$ across domains).

\paragraph{The judge discards some evidence already retrieved.} Most of the final top ten (75.0\%) comes from \oursm's initial top 20, yet the judge omits 29.6\% of the relevant documents in those 20. \oursm's training includes BRIGHT-style relations, such as problems solved by the same technique or pages cited by expert answers. Stating these relations in the instruction does not prevent the omissions. An oracle that chooses the better ranking for each question would reach 54.0 \ndcg, although it requires the relevance labels.

\paragraph{Expert labels favor the judge more clearly.} BRIGHT labels every chunk of a page cited by an expert answer. BRIGHT-Pro's experts retained only 31\% of these gold chunks across the StackExchange domains, rejecting 48\% to 79\% per domain; 197 of the 739 questions retain none. We rescore the 435 held-out questions that keep expert-confirmed gold, leaving each ranking unchanged and treating rejected chunks as non-relevant (Table~\ref{tab:annot}). The judge beats search by 4.6 points with MiniMax-M2.5 (171 questions better, 106 worse, $p<10^{-3}$) and 6.4 with Qwen3.8-27B ($p<10^{-4}$), winning on six of seven domains.

Biology remains the exception: the judge scores 70.8 against search's 78.2 with MiniMax-M2.5, and 71.0 against 81.0 with Qwen3.8-27B. Collapsing the original rankings and labels to cited pages leaves the two roles close (70.24 and 70.20 with MiniMax-M2.5). The judge's advantage is clearest under expert-confirmed chunk labels. \oursm also retains its lead over ReasonEmbed-Qwen3-4B under all three labelings.

\paragraph{Repeated searches mainly improve the ranking on BRIGHT.} Pooling three independent gpt-oss runs adds only 0.5 \ndcg points and leaves Recall@100 at 77.2. The pooled ranking improves \ndcg without increasing recall in the top 100. MiniMax-M2.5's searches likewise raise Recall@100 by only 0.6 points on BRIGHT and 1.1 on TEMPO, compared with 4.7 on R2MED.

\begin{table*}[!t]
\centering
\footnotesize
\setlength{\tabcolsep}{3.1pt}
\resizebox{\textwidth}{!}{%
\begin{tabular}{@{}l|ccccccc|cc|ccc|c@{}}
\toprule
\multicolumn{14}{@{}l}{\textit{BRIGHT} (all 1,384 questions)} \\
& \multicolumn{7}{c|}{StackExchange} & \multicolumn{2}{c|}{Coding} & \multicolumn{3}{c|}{Mathematics} & \\
Ranking & Bio. & Earth. & Econ. & Psy. & Rob. & Stack. & Sus. & Leet. & Pony & AoPS & TheoQ. & TheoT. & Avg. \\
\midrule
\oursm alone (agent setup) & 69.7 & 63.0 & 37.8 & 50.7 & 38.7 & 42.2 & 39.4 & 51.9 & 36.4 & 15.3 & 39.9 & 48.4 & 44.4 \\
\quad + gpt-oss-120b searches & 72.1 & 67.1 & 40.5 & 51.2 & 39.0 & 44.1 & 39.9 & 50.0 & 45.6 & 14.6 & 43.5 & 47.9 & 46.3 \\
\quad + MiniMax-M2.5 searches & 73.4 & 66.6 & 40.0 & 51.2 & 40.0 & 45.7 & 39.9 & 49.0 & 54.5 & 14.5 & 41.5 & 47.5 & 47.0 \\
\quad MiniMax-M2.5 own top ten (judge) & 65.6 & 59.5 & 44.5 & 57.8 & 46.8 & 45.3 & 43.3 & 36.8 & 44.8 & 15.6 & 45.8 & 46.5 & 46.0 \\
\bottomrule
\end{tabular}%
}

\vspace{2mm}

\resizebox{\textwidth}{!}{%
\begin{tabular}{@{}l*{13}{c}c@{}}
\toprule
\multicolumn{15}{@{}l}{\textit{TEMPO} (13 domains, 1,730 questions)} \\
Ranking & Bitc. & Card. & IOTA & Mon. & Econ. & Law & Pol. & Hist. & Quant & Trav. & Work. & Gen. & HSM & Avg. \\
\midrule
\oursm alone (agent setup) & 16.2 & 32.6 & 42.6 & 16.8 & 38.6 & 35.5 & 55.8 & 41.0 & 21.4 & 21.3 & 51.9 & 36.6 & 39.3 & 34.6 \\
\quad + gpt-oss-120b searches & 13.4 & 34.5 & 40.6 & 15.6 & 42.8 & 30.1 & 60.8 & 42.7 & 19.0 & 23.0 & 60.8 & 43.5 & 46.1 & 36.4 \\
\quad + MiniMax-M2.5 searches & 14.6 & 30.8 & 38.4 & 16.1 & 44.1 & 34.3 & 62.2 & 43.1 & 21.9 & 23.2 & 56.4 & 44.1 & 44.2 & 36.4 \\
\quad MiniMax-M2.5 own top ten (judge) & 24.8 & 37.4 & 34.0 & 19.6 & 45.7 & 48.2 & 64.0 & 51.0 & 27.9 & 37.5 & 53.7 & 56.6 & 49.2 & 42.3 \\
\bottomrule
\end{tabular}%
}

\vspace{2mm}

\resizebox{\textwidth}{!}{%
\begin{tabular}{@{}l*{8}{c}cc@{}}
\toprule
\multicolumn{11}{@{}l}{\textit{R2MED} (8 tasks, 876 questions)} \\
Ranking & Biology & Bioinf. & Med.\,Sci. & MedXpertQA & MedQA & PMC-Treat. & PMC-Clin. & IIYi-Clin. & Avg. & Avg. w/o Bio. \\
\midrule
\oursm alone (agent setup) & 67.29 & 63.28 & 62.78 & 21.81 & 27.09 & 47.43 & 33.67 & 22.16 & 43.19 & 39.75 \\
\quad + gpt-oss-120b searches & 70.77 & 60.93 & 62.78 & 32.01 & 46.68 & 49.50 & 39.97 & 22.08 & 48.09 & 44.85 \\
\quad + MiniMax-M2.5 searches & 72.82 & 65.09 & 66.56 & 31.52 & 41.16 & 53.38 & 40.91 & 26.98 & 49.80 & 46.51 \\
\quad MiniMax-M2.5 own top ten (judge) & 65.30 & 69.74 & 70.59 & 41.66 & 53.85 & 71.35 & 46.14 & 30.79 & 56.18 & 54.87 \\
\bottomrule
\end{tabular}%
}
\caption{\textbf{Agents on top of \oursm, per domain.} \ndcg on all questions. \oursm alone is re-run in our agent setup, which re-encodes the corpora and reproduces the official averages within 0.1 points. Searches: \oursm ranks the corpus with the question and the agent's searches (Equation~\ref{eq:fusion}). Judge: the agent's own top ten in NVIDIA's design. MiniMax-M2.5's configuration was chosen on 240 BRIGHT questions (Appendix~\ref{app:agents-setup}).}
\label{tab:agentdomains}
\end{table*}

\begin{table*}[!ht]
\centering
\small
\setlength{\tabcolsep}{4pt}
\resizebox{\textwidth}{!}{%
\begin{tabular}{@{}llccccccccc@{}}
\toprule
& & \multicolumn{3}{c}{BRIGHT} & \multicolumn{3}{c}{TEMPO} & \multicolumn{3}{c@{}}{R2MED} \\
\cmidrule(lr){3-5}\cmidrule(lr){6-8}\cmidrule(l){9-11}
Agent & Ranking & \ndcg & R@10 & Worst & \ndcg & R@10 & Worst & \ndcg & R@10 & Worst \\
\midrule
\multicolumn{2}{@{}l}{\oursm alone} & 44.51 & 49.40 &  & 34.59 & 41.44 &  & 43.19 & 50.94 &  \\
\midrule
gpt-oss-120b, search-only & search & 46.77 & 51.15 & $-1.4$ & 36.38 & -- & $-5.5$ & 48.09 & -- & $-2.4$ \\
\midrule
Qwen3.8-27B, full & judge & 46.70 & 51.88 & $-11.6$ & 43.42 & 54.03 & $+1.0$ & 60.99 & 70.71 & $-7.4$ \\
 & search & 46.88 & 51.20 & $-1.3$ & 36.95 & 43.79 & $-3.5$ & 51.65 & 60.05 & $+2.1$ \\
 & RRF & 49.09 & 53.48 & $-4.6$ & 43.51 & 54.47 & $+2.9$ & 60.45 & 70.66 & $-1.6$ \\
\midrule
MiniMax-M2.5, full & judge & 46.34 & 50.73 & $-14.7$ & 42.29 & 52.34 & $+1.8$ & 56.18 & 64.34 & $-1.8$ \\
 & search & 47.05 & 51.49 & $-2.7$ & 36.41 & 42.76 & $-1.9$ & 49.80 & 57.36 & $+1.8$ \\
 & RRF & 47.69 & 51.74 & $-9.1$ & 41.52 & 51.95 & $+3.0$ & 55.11 & 64.10 & $+0.9$ \\
\bottomrule
\end{tabular}%
}
\caption{The two roles of the agent: \ndcg and Recall@10 (average over domains), and the change in \ndcg on the domain where the ranking does worst against \oursm alone, over domains with at least 30 questions. Search: \oursm's fusion of the question with the agent's searches; judge: the agent's own top ten. BRIGHT: the 1,144 held-out questions; TEMPO and R2MED: all questions. The search-only agent's fused lists were not kept off BRIGHT, so its Recall@10 is missing there.}
\label{tab:svj}
\end{table*}

\begin{table}[!ht]
\centering
\footnotesize
\setlength{\tabcolsep}{3pt}
\resizebox{\columnwidth}{!}{%
\begin{tabular}{@{}lccc@{}}
\toprule
Ranking & BRIGHT gold & Expert gold & Page level \\
\midrule
\oursm alone & 49.44 & 59.29 & 68.46 \\
ReasonEmbed-Qwen3-4B & 43.37 & 54.15 & 62.26 \\
MiniMax-M2.5, search & 51.72 & 60.99 & 70.24 \\
MiniMax-M2.5, judge & 52.54 & \best{65.54} & 70.20 \\
Qwen3.8-27B, search & 51.27 & 60.65 & 70.66 \\
Qwen3.8-27B, judge & 52.04 & \best{67.05} & 70.48 \\
\midrule
Questions & 609 & 435 & 609 \\
\bottomrule
\end{tabular}%
}
\caption{BRIGHT's seven StackExchange domains under three labelings (\ndcg, average over domains, held-out questions). BRIGHT gold: the official labels. Expert gold: only the gold chunks that BRIGHT-Pro's experts kept; each ranking is scored as returned, with the rejected chunks counted as non-relevant, on the questions that keep expert gold. Page level: rankings collapsed to pages, a page being relevant if any of its chunks is gold.}
\label{tab:annot}
\end{table}

\section{Self-Distillation for Deep-Research Retrieval}
\label{app:dr}

Deep-research agents search long web documents using their current reasoning and a query. After reading the results, they write further reasoning that can serve as privileged training input. We test this extension of self-distillation on BrowseComp-Plus \citep{chen2025browsecompplus}, comparing transfer of \oursm's weights with transfer of its training objective.

\subsection{Setting}
\label{app:dr-setting}

\paragraph{Data and evaluation.} BrowseComp-Plus contains 830 questions and 100,195 web documents. We randomly split the questions into 230 for development and 600 for test. The length prior and the composition of \oursag's weight average were fixed on development questions. The scaffold changes described below were compared with the standard scaffold on all questions and are shared by every retriever we compare. The benchmark's Qwen3-32B grader \citep{yang2025qwen3} scores answer accuracy. Single-run accuracy comparisons use McNemar's exact test; comparisons of per-question mean correctness over two runs use a two-sided paired sign test.

We also evaluate the retrievers on the inputs an agent actually sends, using \emph{agent-call replay}. Each search call from a saved MiniMax-M2.5 run is re-issued with its reasoning and query, without the length prior. We score the top ten documents against the question's evidence documents by \ndcg and average over that question's calls. Two saved runs supply the calls: one searched with AgentIR-4B and the other with \oursdr.

\paragraph{\oursdr: transferring the weights.} AgentIR's released data \citep{agentir2026} contains 5,238 rows from 249 trajectories, pairing the reasoning before a search and the search query with documents that answer it. We follow its recipe but initialize from \oursm instead of Qwen3-Embedding-4B: LoRA rank 16, $\alpha=64$, learning rate $10^{-4}$, temperature 0.01, seven negatives and two epochs. The resulting model is \oursdr.

Long web pages introduce a length bias. \oursm's top five BrowseComp-Plus results have a median of 3,006 words, compared with 839 for evidence documents. The search tool therefore subtracts a length prior, $S'(d)=s(q,d)-\lambda\log w(d)$, where $w(d)$ is the document's word count and $\lambda=0.02$ is chosen on development questions.

\paragraph{Transferring the objective with later reasoning.} We also train from Qwen3-Embedding-4B with AgentIR's data and recipe, adding self-distillation from reasoning written after the agent has seen the search results. This uses hindsight as privileged information, following the idea of posterior guidance in retrieval \citep{paranjape2022hindsight}. For a row at turn $k$, the teacher reads the reasoning before the search, the reasoning from the nearest later turn that has one, and the search query, up to 1,024 tokens. Of the 5,238 rows, 4,947 have a later reasoning turn; the others use their own text.

We use pooled vectors for this teacher because token-level matching favors long web documents. At the starting checkpoint, the token-level score's correlation with candidate log length averages 0.47 within a row (Spearman), compared with 0.19 for pooled cosine similarity. We therefore set $t(r,d)=\mathbf{e}_r^{\top}\mathbf{e}_d$, with $\mathbf{e}_r$ computed by the student without gradient. Equations~\eqref{eq:pt} and~\eqref{eq:lsd} otherwise remain unchanged, with distillation weight one after 50 optimizer steps.

\paragraph{Regraded labels.} We train two further models without self-distillation: the original recipe and a version whose labels are regraded by the Qwen3.8-27B grader of Section~\ref{sec:graded}. In the latter, 30.9\% of rows have a positive with $\mathbb{E}[g]\le 2$. We replace it with the highest-graded negative having $\mathbb{E}[g]\ge 4$ when one exists (58 rows); otherwise, the row is excluded from the contrastive loss (1,560 rows). We also remove 236 remaining negatives with $\mathbb{E}[g]\ge 4$ from their queries' candidate sets.

\paragraph{\oursag: averaging the models.} \oursag is the uniform weight average of the recipe-only, regraded-label and self-distilled models \citep{wortsman2022soups}. They share a base, so the average adds the mean of their LoRA updates to that base. The result is one 4B encoder that produces one vector per text. Like AgentIR-4B, it searches with the agent's reasoning and query, without the length prior.

\paragraph{Agent scaffold.} We extend BrowseComp-Plus's search-only tool loop in four ways. Search returns ten results instead of five, each of 512 tokens; \texttt{get\_document} returns a full document; \texttt{find} returns up to eight passages matching a pattern; and the instruction asks the agent to check one question constraint at a time, with up to about 40 searches. MiniMax-M2.5 is the agent in every run. We keep this scaffold fixed while changing the retriever and its search input, as specified in Table~\ref{tab:bcp}.

\subsection{Results}
\label{app:dr-results}

\begin{table}[!t]
\centering
\footnotesize
\setlength{\tabcolsep}{2.4pt}
\resizebox{\columnwidth}{!}{%
\begin{tabular}{@{}lcccc@{}}
\toprule
& \multicolumn{2}{c}{Evidence \ndcg} & \multicolumn{2}{c}{Agent-call replay} \\
\cmidrule(lr){2-3}\cmidrule(l){4-5}
Retriever & no prior & prior & AgentIR & \oursdr \\
\midrule
Qwen3-Emb.-8B & 20.98 & 23.17 & -- & -- \\
\oursm (BRIGHT) & 11.52 & 18.44 & -- & -- \\
\oursdr & 20.98 & 24.79 & 45.70 & 44.64 \\
\midrule
AgentIR-4B (released) & \best{28.47} & \best{28.64} & 48.44 & 47.30 \\
AgentIR recipe (ours) & 26.17 & 24.83 & 47.38 & 46.50 \\
\quad + self-distillation & 26.48 & 25.76 & 48.78 & 47.76 \\
\oursag (average) & 27.24 & 26.36 & \best{49.43} & \best{48.44} \\
\bottomrule
\end{tabular}%
}
\caption{Deep-research retrievers on the 600 BrowseComp-Plus test questions. Evidence \ndcg: the question as the query, scored against its evidence documents, without and with the length prior. Agent-call replay: every search call of a saved MiniMax-M2.5 run re-issued with the agent's reasoning and query (no prior), for the run that searched with AgentIR-4B and the run that searched with \oursdr. Qwen3-Emb.-8B: Qwen3-Embedding-8B.}
\label{tab:drret}
\end{table}

\paragraph{Adapting the weights improves evidence retrieval.} With the question as input, \oursm scores 11.52 \ndcg on the 600 test questions, compared with 20.98 for Qwen3-Embedding-8B (Table~\ref{tab:drret}). Length correction raises \oursm to 18.44. Training on AgentIR's data raises it to 20.98 without the prior and 24.79 with it, but the released AgentIR-4B remains stronger (28.47 without the prior). \oursag reaches 27.24, with 188 questions better and 227 worse than AgentIR-4B ($p=0.06$); their development scores are nearly identical (25.81 and 25.83). Adaptation also changes performance on the original task: \oursdr scores 38.64 on BRIGHT, 5.8 points below \oursm but above the published retriever-only models in Table~\ref{tab:bright}.

\begin{table}[!t]
\centering
\footnotesize
\setlength{\tabcolsep}{2pt}
\begin{tabular}{@{}lcccc@{}}
\toprule
Retriever & Runs & Acc. (830) & Acc. (test) & Recall \\
\midrule
Qwen3-Emb.-8B & 1 & 69.52 & 70.67 & 71.2 \\
\oursdr & 1 & 76.75 & 78.33 & 79.2 \\
AgentIR-4B & 2 (mean) & 79.34 & 81.25 & 83.7 \\
\oursag & 2 (mean) & 79.10 & 80.25 & 84.1 \\
\bottomrule
\end{tabular}
\caption{MiniMax-M2.5 on BrowseComp-Plus with our scaffold: accuracy on all 830 and on the 600 test questions, and evidence recall of the run. Qwen3-Embedding-8B searches with the query alone; the other retrievers search with the agent's reasoning and query, \oursdr also with the length prior. The AgentIR-4B and \oursag rows are means of two independent runs each, recall included. Qwen3-Emb.-8B: Qwen3-Embedding-8B.}
\label{tab:bcp}
\end{table}

\paragraph{The retrieval component matters inside the agent.} Replacing \oursdr, its reasoning input and its length prior with the standard Qwen3-Embedding-8B searcher lowers accuracy on all 830 questions from 76.75\% to 69.52\% (53 questions improve, 113 decline; $p<0.001$). Evidence recall falls from 79.2\% to 71.2\%, even though the agent makes more searches (15.9 against 13.3 per question). This comparison changes the retriever, its input and the length correction together.

AgentIR-4B reaches 79.34\% across two runs in the same scaffold. Against \oursdr's run, it is better on 78 questions and worse on 54 in the first run ($p=0.045$), and better on 75 and worse on 56 in the second ($p=0.12$). Thus, initializing AgentIR's recipe from \oursm gives no advantage over the released AgentIR model. Both adapted retrieval components improve on the standard searcher (Table~\ref{tab:bcp}).

\paragraph{Self-distillation improves the ranking of the agent's searches.} Our reproduction of AgentIR's recipe scores 26.17 on test evidence retrieval and 25.48 on development, below the released model's 28.47 and 25.83. It also trails on both replay sets (Table~\ref{tab:drret}). Adding only self-distillation from later reasoning improves replay \ndcg by 1.40 points on the AgentIR-4B calls and 1.26 on the \oursdr calls. The respective question counts are 368 better and 209 worse, and 353 better and 217 worse ($p<10^{-7}$ for each). This controlled comparison supports the contribution of the privileged reasoning.

The averaged \oursag model also outperforms released AgentIR-4B on both replay sets, including AgentIR-4B's own calls: 49.43 against 48.44 (348 questions better, 233 worse). On \oursdr's calls, it scores 48.44 against 47.30 (350 better, 224 worse; $p<10^{-5}$ for each comparison).

\paragraph{Agent accuracy remains similar.} Over two runs each, \oursag answers 79.10\% of all questions and AgentIR-4B 79.34\% (Table~\ref{tab:bcp}). Comparing per-question mean correctness, \oursag is better on 81 questions and worse on 87 ($p=0.70$). Their evidence recall is 84.1\% and 83.7\%, respectively; on the 600 test questions, accuracy is 80.25\% and 81.25\%. Each system's runs differ by 0.4 to 0.6 points. The replay gains therefore do not yield a clear improvement in final answer accuracy. For context, AgentIR-4B with gpt-oss-120b reports 66.99\% in its authors' setup \citep{agentir2026}.

\end{document}